# Nonlinear matrix computation through linear photonic recurrence

Yang Shi[1]†, Hailing Liu[2]†, Lingzhi Luo[1,3]†, Kunyu Wu[1]†, Yizhi Wang[1],Tongyun Li[1], Chen Li[2], Xin Zhang[4,*], Chunhui Yao[1,3], Yaqian Zhao[2], Jianji Dong[5], Yu Yu[5], Ian White[6], Richard Penty[1], Qixiang Cheng[1,3,*]

[1]Electrical Engineering Division, Department of Engineering, University of Cambridge, Cambridge, CB3 0FA, UK.

[2]IEIT SYSTEMS (Beijing) Co., Ltd., Beijing 100095, China.

[3]GlitterinTech Limited, Xuzhou 221000, China.

[4]IEIT SYSTEMS Co., Ltd., Jinan 250101, China.

[5]Wuhan National Laboratory for Optoelectronics & School of Optical and Electronic Information, Huazhong University of Science and Technology, Wuhan 430074, China

[6]Department of Electronic and Electrical Engineering, University of Bath, Bath, U.K.

*Corresponding author. Email: zhangxin_lc@ieisystem.com (X.Z.); qc223@cam.ac.uk (Q.C.).

†These authors contributed equally to this work.

**Abstract:** Programmable photonic processors provide a versatile platform for high-throughput, low-latency computation in signal processing, machine learning and scientific computing. However, their native linear operations do not directly realize nonlinear matrix mappings, such as eigensolutions and matrix functions, limiting their use in scientific computing. Here we establish a common framework for nonlinear matrix computation through linear photonic recurrence. By selecting the initial state and temporally programmed inputs, and using positive–negative encoding where required, the same all-optical recurrence supports eigenvalue and eigenvector extraction, matrix polynomial evaluation, and matrix-function operations. Experiments on a silicon nitride processor achieve high accuracies >99% for eigenvalues and >94% for matrix polynomial and function evaluations. We further characterize the accuracy, convergence, and repeatability of the eigensolver. The framework also extends to elementwise tanh evaluation, illustrating a route to nonlinear activation functions used in neural networks. A network application combines experimental spectral assessment with matrix-exponential diffusion on the same graph, linking topology to signal evolution and predicting a 50-fold speedup over a CPU arithmetic baseline. These results establish a route to nonlinear matrix computation through programmable linear dynamics in network analysis and scientific computing.

## 1 Introduction

Programmable photonic processors combine parallel optical propagation with reconfigurable linear transformations, enabling high-throughput computing with low latency [1–5]. Key operations include matrix multiplication [1,6], convolution [7] and Fourier transformation [2,8]: with a prescribed matrix or kernel, each implements a linear mapping of the input optical state. These operations provide computational building blocks for signal processing [9], machine learning [10,11] and scientific computing [8,12]. Programmability allows the same circuit to implement different transformation matrices, establishing a flexible hardware foundation for optical computing.

However, applications in scientific computing often require nonlinear matrix computations beyond linear transformations. For example, eigenvalues and eigenvectors reveal characteristic modes [13], matrix inversion recovers unknown quantities from linear equations [12,14], and matrix exponential and trigonometric functions describe evolution and oscillatory responses [15,16]. Specifically, eigenvalue analysis and matrix-function evaluation are closely connected: the former identifies the underlying modes, while the latter determines how these modes contribute to the system response. Here, nonlinearity refers to the mapping from the matrix entries to the desired eigenpairs or matrix function, which generally does not obey superposition [15]. The distinction concerns the mathematical dependence on the matrix, rather than an optical nonlinear response [17]. A single pass through a linear photonic processor only forms matrix–vector multiplication (MVM) and cannot generally perform the required nonlinear computation, limited by the mathematical form. Extending linear photonic operations to these tasks therefore requires a computational framework beyond single-pass matrix operation.

Existing photonic approaches broadly follow two routes: learning-based estimation and direct iterative or recursive computation. Learning-based approaches obtain task-specific mappings or modal representations through neural network training or adaptive optimization [18,19]. Their accuracy and generalization depend on the training distribution and model design. A reported photonic neural network-based eigensolver achieves a 78.8% accuracy for $2 \times 2$ real symmetric matrices [18]. On the other hand, direct iterative or recursive approaches compose linear photonic operations according to explicit mathematical recurrences [20–24]. Hybrid implementations use optical–electrical–optical (OEO) conversion and electronic storage between optical operations, resulting in data-transfer overhead [20–22]. Optical-feedback schemes reuse intermediate states directly in the optical domain for matrix inversion and equation solving [23,24]. Although optical feedback avoids repeated electronic regeneration, these demonstrations primarily target particular inverse or equation-solving tasks. Extending optical recurrence to a common programmable framework for nonlinear computation, especially spectral extraction and diverse matrix-function actions, would broaden its computational scope.

Here we establish a common framework for nonlinear matrix computation through linear photonic recurrence, encompassing eigenvalue and eigenvector extraction, matrix polynomial evaluation and matrix-function actions. With the logical target matrix fixed, free evolution extracts spectral modes through power iteration, while coefficient-weighted inputs drive polynomial and matrix-function evaluation. These modes use the same programmable silicon nitride (SiN) matrix core, with the computational task selected by the initial state and input sequence. Positive–negative decomposition provides an intensity-based representation of signed matrices and coefficients. Experiments recover eigensolutions of nonnegative and signed matrices; the representative $4 \times 4$ nonnegative example yields eigenvalue accuracy above 99%. For $4 \times 4$ eigenvalue computation, an integrated-loop model predicts a 50-fold speedup for the iteration stage. For a common $4 \times 4$ matrix, quartic polynomial and matrix exponential actions achieve relative errors of 3.01% and 0.47%, respectively. The formulation also extends to reconstruction of the full matrix exponential and cosine from basis-vector inputs and elementwise tanh evaluation through diagonal-matrix encoding. Finally, a network example combines the measured eigenvalue comparison with matrix-exponential diffusion on the same graph. This application links structural analysis to dynamical response, illustrating the complementary roles of eigenvalue and matrix-function computation. Together, these capabilities broaden the scope of programmable linear photonics in network analysis and scientific computing.

# 2 Principle of recurrent photonic matrix computation

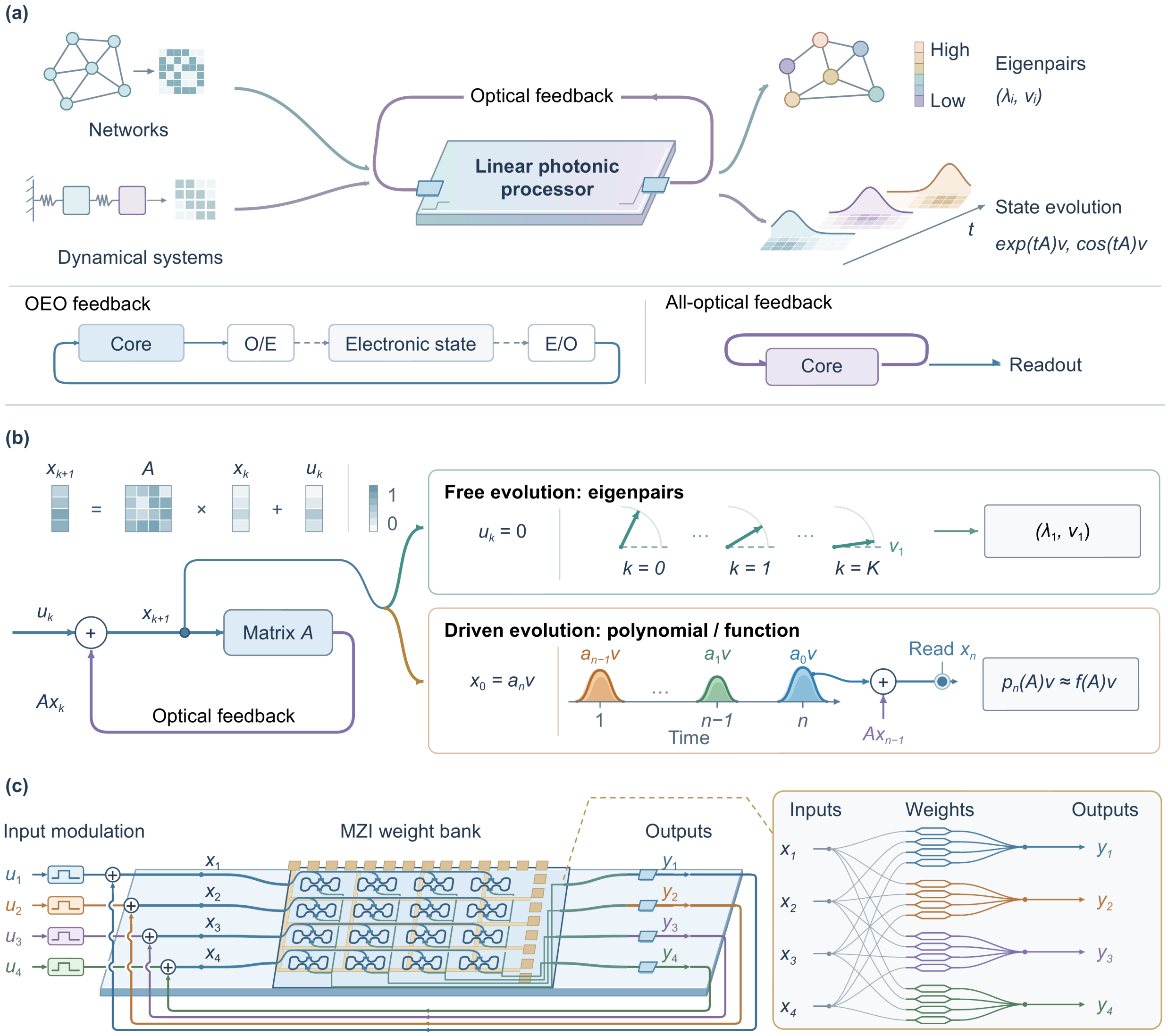

**Fig. 1. Recurrent photonic computation of eigenpairs and matrix functions. (a)** Concept of reusing a linear photonic processor for spectral analysis and dynamical-state evolution. Optical–electrical–optical (OEO) and all-optical feedback both reuse one matrix core; the intermediate state is regenerated electronically or recirculated optically, respectively. **(b)** The common recurrence combines a matrix transformation with an injected vector. With no subsequent input, free evolution approaches a dominant eigenvector. Coefficient-weighted inputs drive Horner evaluation of a matrix polynomial and approximate a matrix-function action. **(c)** Physical architecture with input modulation and addition, a programmable Mach–Zehnder interferometer (MZI) weight bank, output readout and optical feedback. The inset resolves the broadcast-and-select topology: each input is distributed to four programmable weights, and weighted contributions are combined at each output.

A linear photonic processor performs a matrix–vector transformation in each pass. Returning its output to the same matrix core enables repeated transformations to build up eigenpairs and matrix functions (Fig. 1(a)). These computations describe, for example, structural modes in networks and state evolution in dynamical systems. Both OEO conversion and all-optical recurrence reuse a single matrix core [25]. In the former, the intermediate state undergoes OEO conversion in each cycle; in the latter, the used optical feedback carries the state directly into the next cycle, alleviating the bandwidth and latency limitations of optoelectronic conversion. Each cycle combines the matrix-transformed state with a programmed input (Fig. 1b). Defining the logical state $x_k$ at the input of the matrix core, after this combination, gives the simple update:

$$x_{k+1} = Ax_k + u_k \tag{1}$$

where $A$ is the effective matrix for one cycle and $u_k$ is the injected vector, with feedback and injection factors included. The initial state and subsequent inputs select two computational modes: free evolution for eigenvalue and eigenvector extraction, and driven evolution for matrix polynomials and functions.

In free evolution, an initial state $x_0$ is injected and subsequent inputs are set to zero. Each pass applies the same matrix, producing the power sequence in Eq. (2). When one eigenvalue dominates in magnitude and the initial state excites its mode, the state direction approaches the corresponding eigenvector (power iteration algorithm) [26,27]. After convergence, the recorded state provides an estimate of the corresponding eigenvector $v$, and the eigenvalue is calculated electronically using the Rayleigh quotient:

$$x_k = A^k x_0, \quad \lambda = \frac{v^T A v}{v^T v} \tag{2}$$

For real symmetric matrices, further eigenpairs can be obtained by removing the contribution of an extracted mode from the matrix (deflation), reprogramming the core and starting a new optical recurrence.

In driven evolution, a sequence of coefficient-weighted inputs builds a matrix polynomial. Horner's method arranges the polynomial as nested matrix multiplications and additions, so that each step maps directly onto one optical cycle:

$$p_n(A)v = A\left[\cdots A\left[A(a_n v) + a_{n-1} v\right] + \cdots + a_1 v\right] + a_0 v \tag{3}$$

Here $a_0, \ldots, a_n$ are the polynomial coefficients and $v$ is the input vector. The state is initialized as $x_0 = a_n v$, and the injected vectors $u_k$ are set successively to $a_{n-1}v, \ldots, a_0 v$. After the final input is added, the output state is $x_n = p_n(A)v$, as shown in Fig. 1(b). Therefore, the power iteration for solving eigenpairs is a special case of this method. Choosing coefficients from a suitable polynomial approximation extends this procedure to arbitrary matrix functions, such as the exponential and cosine. The polynomial degree sets the number of cycles and is chosen for the target matrix and required accuracy. The output directly gives the function action $f(A)v$, which describes the evolution or response of the input state. If the full matrix $f(A)$ is required, repeating the calculation with all basis-vector inputs gives its columns. Although not the primary focus of this work, encoding a vector as a diagonal matrix also enables elementwise evaluation of nonlinear activation functions, a key operation in optical neural networks (see Section 5).

The physical implementation uses a programmable Mach–Zehnder interferometer (MZI) weight bank in a broadcast-and-select topology, an input coupling stage and optical feedback (Fig. 1(c)). The weight bank performs MVM by summing weighted optical intensities, and the feedback path returns the output for the next cycle. With optical intensities as states and MZI transmissions as weights, this architecture directly supports only nonnegative matrix–vector operations. Signed matrices, negative polynomial coefficients and signed intermediate states are represented in all-optical recurrence using positive–negative decomposition. Writing $A = A^+ - A^-$, where $A^+$ contains the positive entries and $A^-$ contains the magnitudes of the negative entries, gives the nonnegative matrix $H$ in Eq. (4). An $N$-component signed state is carried by $2N$ nonnegative optical channels and recovered by subtracting the paired channels using $D$, where $I$ is the $N \times N$ identity matrix. The initial state and injected vectors use the same encoding, supporting both computational modes. The equivalence and implementation details are given in Supplementary Note S1.

$$H = \begin{bmatrix} A^+ & A^- \\ A^- & A^+ \end{bmatrix}, \quad D = \begin{bmatrix} I & -I \end{bmatrix} \tag{4}$$

## 3 Programmable photonic implementation

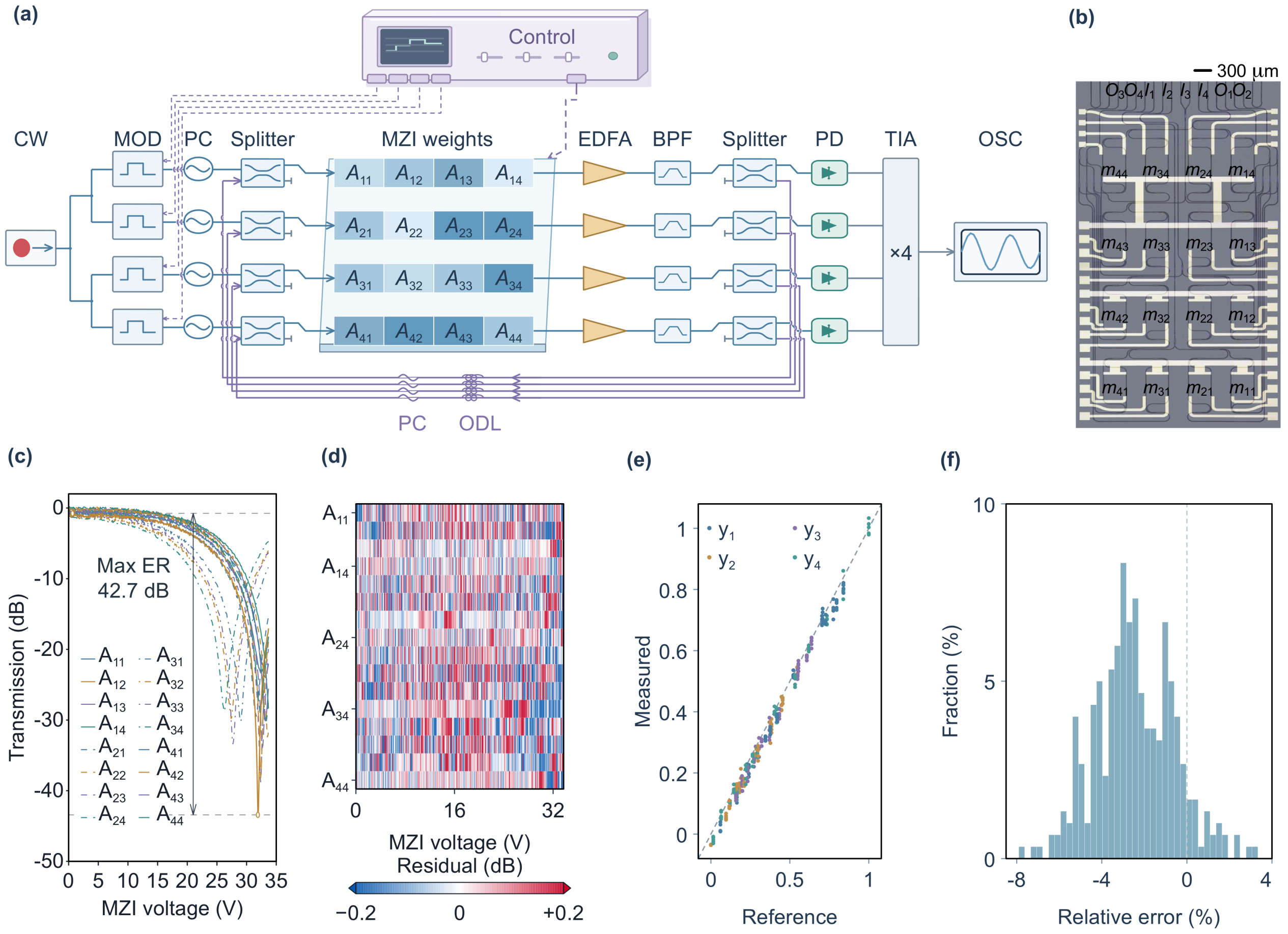

**Fig. 2. Programmable SiN processor and single-pass MVM characterization. (a)** Optical recurrent architecture with electrical programming and readout. CW, continuous-wave laser; MOD, intensity modulator; PC, polarization controller; EDFA, erbium-doped fiber amplifier; BPF, band-pass filter; PD, photodetector; TIA, transimpedance amplifier; OSC, oscilloscope; ODL, optical delay line. **(b)** Micrograph of the $4 \times 4$ MZI weight bank. **(c)** Transmission–voltage responses of the 16 cells, with a maximum extinction ratio of 42.7 dB. **(d)** Calibration residuals, $10 \log_{10}(P/P_{fit})$, for 360 voltage samples per cell. **(e)** Measured and reference MVM outputs. Five matrices, three inputs per matrix and five acquisitions per output give 300 scalar readings. **(f)** Distribution of signed range-normalized errors.

Figure 2(a) depicts the experimental setup implementing the all-optical recurrent arrangement. The fabricated SiN processor contains 16 MZI cells arranged as a $4 \times 4$ weight bank, with thermo-optic phase shifters for electronic programming. Optical intensities encode the state, and the calibrated MZI transmissions encode the mapped matrix. External erbium-doped fiber amplifiers (EDFAs) compensate loop loss, band-pass filters limit out-of-band amplified spontaneous emission, and optical delay lines align the four feedback channels. The input coupling stage admits the initial state and, for function evaluation, the coefficient-weighted input sequence. Tapped outputs are used for detection. In the all-optical architecture, a programmed matrix can remain fixed between optical passes. The matrix remains fixed during each recurrence; therefore, thermo-optic settling affects matrix loading and outer updates but not the interval between successive optical passes through a programmed matrix. The processor micrograph is shown in Fig. 2(b). The independently programmed weights support a nonnegative four-component state, or a two-component signed problem under the doubled-channel encoding. Detailed chip fabrication, experimental procedures and the optical/electrical control arrangements are described in Methods.

The 16 weight cells are calibrated from their transmission–voltage responses, as shown in Fig. 2(c). The highest measured extinction ratio is 42.7 dB. The measured voltage sweep covers the 0–$\pi$ phase-tuning range, supporting normalized intensity-weight encoding over the nominal 0–1 range. Fitting these responses establishes a calibration between applied voltages and effective MZI transmission weights (Supplementary

Note S2). Figure 2(d) shows the residual map for 16 cells and 360 voltage samples per cell. The residual is defined as $10\ log_{10}(P/P_{fit})$ and the per-cell root-mean-square (RMS) residuals range from 0.095 to 0.194 dB, indicating good agreement between measured results and fitted curves. Closed-loop weight calibration follows the method in our previous work [12]. The effective matrix weights, including path losses and amplifier gain, are determined from the evolution of circulating calibration pulses. Relative photodetector responses and reference voltages provide a common scale for the measured outputs. The adopted pulse width and pulse period are 75 ns and 225 ns, respectively. The pulse period is determined by the round-trip propagation delay of the fiber loop. The detailed closed-loop calibration procedure is given in Supplementary Note S3.

Before computing eigenpairs and matrix functions, we first assess the accuracy and reliability of single-pass MVM. The test uses five $4 \times 4$ nonnegative matrices and three random nonnegative input vectors per matrix. Each of the four output components is acquired five times, giving 15 matrix–input problems and 300 scalar readings (Supplementary Note S4). Figure 2(e) shows close agreement between the measured outputs and digital targets under a common calibration and output scale, with an aggregate root-mean-square error (RMSE) of 0.0356. Figure 2(f) shows the distribution of output errors normalized by the target range $R$, defined as the difference between the maximum and minimum digital target values over the complete test set. The resulting range-normalized error, $NRMSE = RMSE/R$, is 3.1%, corresponding to an equivalent computational precision of $B = log_2(R/RMSE) = 5.01$ bit. These measurements establish a quantitative accuracy baseline for the subsequent recurrent calculations.

# 4 Eigenvalue and eigenvector computation

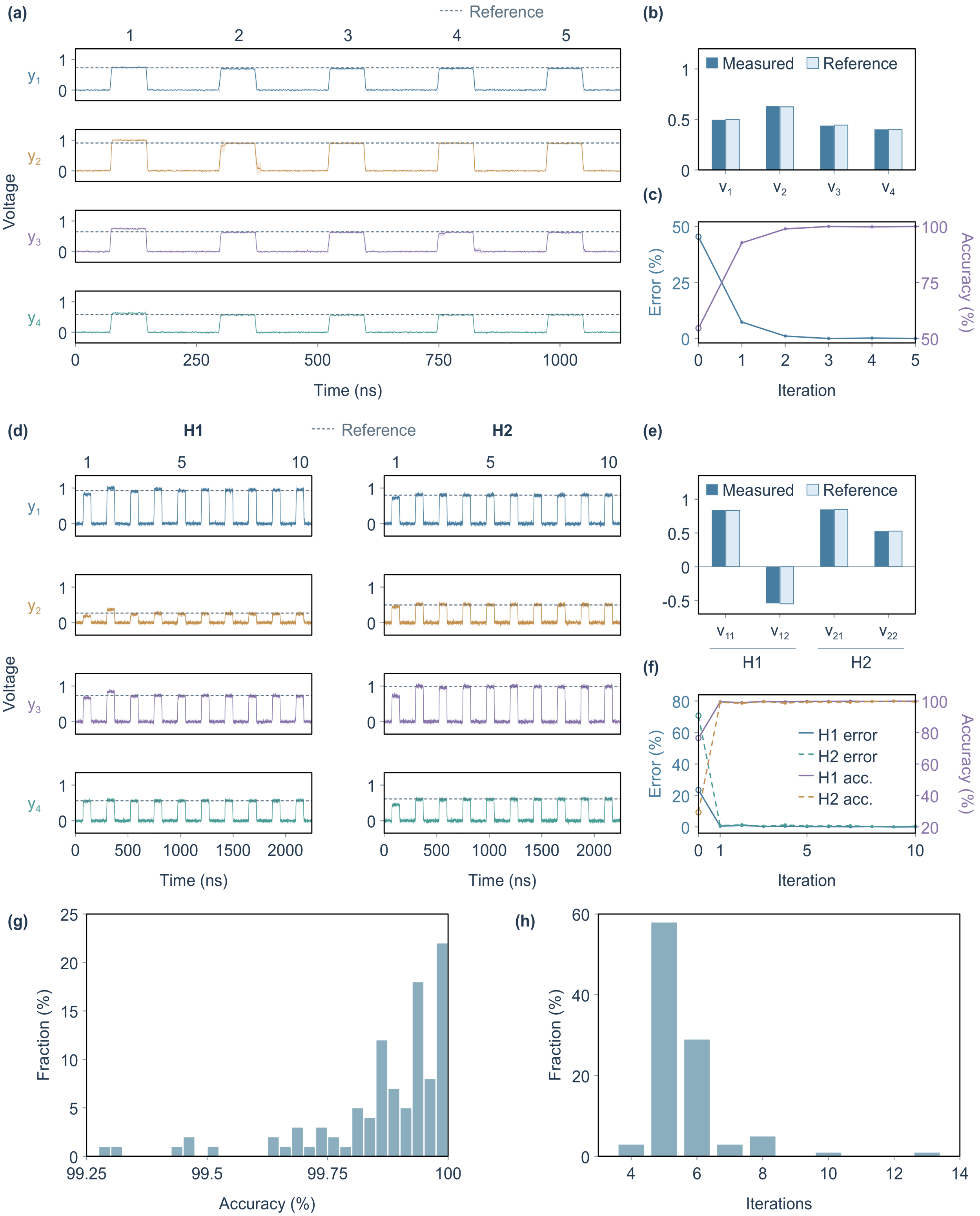

**Fig. 3. Eigenvalue and eigenvector extraction and statistical performance.** **(a)** Four recorded output components over five iterations for a $4 \times 4$ nonnegative matrix; dashed lines indicate reference component levels. **(b)** Recovered dominant eigenvector and digital reference. **(c)** Relative eigenvalue error and accuracy versus iteration. Hollow markers at iteration 0 represent the recorded initial state. **(d)** Encoded component sequences for the $H_1$ and $H_2$ calculations of signed problems. **(e)** Signed eigenvector components recovered by paired-channel subtraction. **(f)** Eigenvalue errors and accuracies for $H_1$ and $H_2$, reaching final accuracies of 99.86% and 99.91%. Distributions of accuracy **(g)** and stopping iteration **(h)** for 100 trajectories from 50 positive $4 \times 4$ matrices and two initial states per matrix.

We first implement free-evolution iteration without an additive input after initialization. Figure 3(a) shows the four recorded channels for a representative $4 \times 4$ nonnegative matrix over five displayed passes. We identify convergence at the first iteration for which the $L_2$ norm of the difference between successive unit-normalized state vectors is below 0.02 for three consecutive steps. The small changes in waveform amplitude across the displayed passes reflect rapid initial convergence of power iteration for this matrix, with an eigenvalue accuracy above 90% already achieved after the first iteration. Repeated matrix actions bring the state towards the dominant eigenvector direction, and the recovered vector agrees with the digital reference (Fig. 3(b)). The eigenvalue is obtained electronically from the recovered direction using the Rayleigh quotient. As shown in Fig. 3(c), the final value is 99.96%, with a relative eigenvalue error of 0.044%. The hollow marker at iteration 0 is calculated from the recorded initial input. The measured errors fluctuate rather than decrease monotonically. The calculated matrix, initialization and decoding procedure are given in Supplementary Note S5.

A signed $2 \times 2$ matrix $A_{S1}$ is represented by a $4 \times 4$ nonnegative operator $H_1$ using the positive–negative encoding. After calculating the dominant eigenvalue, the matrix $A_{S2}$ obtained by removing its dominant mode is then represented by the nonnegative operator $H_2$. As in the nonnegative-matrix case, Fig. 3(d) shows the temporal evolution of the encoded states for the $H_1$ and $H_2$ eigenvalue calculations. Subtracting the paired channels recovers the signed eigenvector components, including the negative component, as shown in Fig. 3(e). Figure 3(f) shows eigenvalue errors and accuracies for different iterations. The measured accuracies reach 99.86% and 99.91% for the two eigenvalues, respectively. These results demonstrate eigenvector recovery for both nonnegative and signed problems using the same framework.

To evaluate reliability across different matrices and quantify the required iteration count, we test 50 random $4 \times 4$ strictly positive matrices with two positive initial states per matrix, yielding 100 completed trajectories. For each trajectory, the first readout satisfying the convergence criterion above is selected. Figure 3(g) shows a mean eigenvalue accuracy of 99.89%, with all 100 assigned readouts exceeding 99%, indicating consistent accuracy across the tested matrices and initial states. Figure 3(h) shows stopping iterations ranging from 4 to 13, with a mean of 5.6 iterations. Supplementary Note S6 gives the sample structure and stopping criterion. At the optical round-trip interval of 225 ns, this mean iteration count corresponds to an estimated computing time or latency of approximately 1.26 μs. This latency is currently limited by the macroscopic fiber loop used in the proof-of-concept experiment. In a fully integrated implementation, where the recurrence path is implemented on chip, the computation time would be substantially reduced and determined predominantly by the chip-level propagation length.

## 5 Matrix polynomial and function evaluation

In contrast to the free evolution used for eigensolution extraction, driven evolution combines repeated optical matrix actions with coefficient-weighted inputs to evaluate matrix polynomials and functions (Fig. 4(a)). We demonstrate matrix polynomials of different degrees and a range of elementary matrix functions, then extend the calculation to a complete matrix function reconstruction and an elementwise vector nonlinearity. The polynomial, exponential and full-matrix examples use the same $4 \times 4$ nonnegative matrix. The matrix, input vectors and coefficient sequences are provided in Supplementary Notes S7–S8.

For the polynomial example, we evaluate $p_4(A) = 0.035A^4 + 0.14A^3 + 0.05A^2 + 0.4A + 0.8I$ with $v = (0.45, 0.85, 0.25, 0.55)^T$. The seed is 0.035v, and four successive Horner updates introduce 0.14v, 0.05v, 0.4v and 0.8v. The four-channel records in Fig. 4(b) track the intermediate outputs, and Fig. 4(c) compares the final decoded vector with the polynomial reference. The relative error is 3.01%, corresponding to 96.99% accuracy. Each displayed step represents an optical matrix action followed by addition of the corresponding coefficient-weighted input. Additional polynomial examples are provided in Supplementary Note S7.

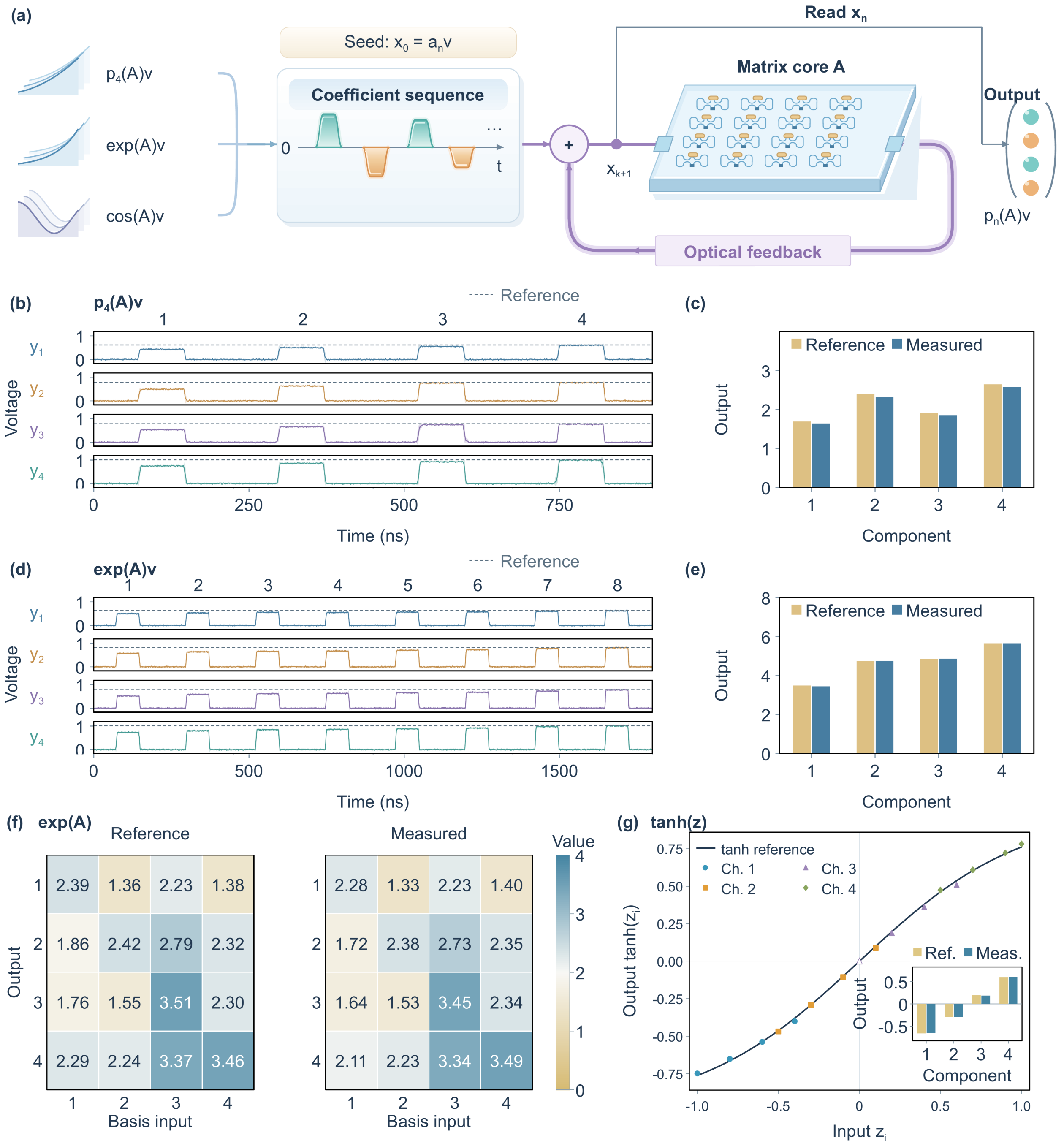

**Fig. 4. Matrix polynomial and function evaluation by driven recurrence.** **(a)** Coefficient-programmed recurrence for polynomial and matrix-function actions. **(b)** Recorded component sequences during the four Horner steps for quartic polynomial evaluation. **(c)** Comparison of the final quartic-polynomial output with the reference, with a relative vector error of 3.01%. **(d)** Recorded component sequences during the eight Horner steps for matrix-exponential evaluation. **(e)** Comparison of the final output with exp(A)v, with a relative vector error of 0.47%. **(f)** Reference and measured exp(A), reconstructed from four basis-vector inputs using a common amplitude calibration. The relative Frobenius error is 3.15%. **(g)** Elementwise tanh evaluation through diagonal-matrix encoding. Symbols distinguish the four logical components; the hollow zero marker denotes a known structural zero. The inset compares one four-component output with its reference, with a relative error of 1.75%. Panels (b–f) use the same $4 \times 4$ target matrix.

A matrix-function action evaluates the output vector $f(A)v$ for a given input, whereas full reconstruction determines all entries of the matrix $f(A)$. The matrix exponential uses the degree-8 approximation $p_8(A) = \sum_{k=0}^{8} \frac{A^k}{k!}$ and $v = (0.2, 0.5, 0.8, 0.4)^T$. For this matrix and input, numerical truncation contributes a relative error as low as 0.053%. Eight Horner updates produce the four-channel sequence, as shown in Fig. 4(d). The final vector agrees with exp(A)v with a relative error of 0.47%, or 99.53% accuracy (Fig. 4(e)). The analysis of total, implementation and truncation errors, together with results for other matrix functions, is presented in Supplementary Note S8. A full matrix function can be recovered by applying the same programmed operation to the standard basis vectors. Each run returns one column, so the reconstructed matrix has the form $\hat{F} \approx [f(A)e_1, f(A)e_2, f(A)e_3, f(A)e_4]$. Figure 4(f) reconstructs exp(A) using four basis-vector inputs and the degree-8 exponential polynomial. The reference and measured matrices retain the same calibrated amplitude scale. The measured relative Frobenius error is $\varepsilon_F = \frac{\|\hat{F} - exp(A)\|_F}{\|exp(A)\|_F} = 3.15\%$. The basis-vector procedure and additional full cosine reconstruction are given in Supplementary Note S9.

The same matrix-function approach also provides an extension to elementwise nonlinear activation functions. For a four-component vector $z$, programming the diagonal matrix $Z = diag(z_1, z_2, z_3, z_4)$ gives $tanh(Z)\mathbf{1} = [tanh(z_1), tanh(z_2), tanh(z_3), tanh(z_4)]^T$. Here, **1** denotes the four-component all-ones vector. A degree-7 odd polynomial approximation to tanh evaluates all four components using a common coefficient sequence. Figure 4(g) compares the measured tanh outputs with the reference curve over [−1, 1], with the inset showing a representative vector result. For the illustrated input $z = (-0.8, -0.3, 0.2, 0.7)^T$, the reference output is approximately $(-0.664, -0.291, 0.197, 0.604)^T$. For the inset, the measured output is $(-0.652, -0.291, 0.187, 0.609)^T$, with a relative error of 1.75%. The diagonal-matrix mapping, approximation settings and test details are given in Supplementary Note S10.

## 6 Network spectral analysis and diffusion

We next use network analysis to illustrate the complementary roles of the two computational modes. Spectral information characterizes graph structure, whereas a matrix-exponential action predicts how a signal propagates over the same graph [28,29]. We build a small-scale datacenter subnetwork using seven commercial servers and four switches and measured its data-transfer throughput and latency to construct the weighted graph shown in Fig. 5(a). For symmetric weights W, the graph Laplacian matrix is $L = D_g - W$, where $D_g$ contains the weighted node degrees. The measurement procedure and graph matrices are given in Methods and Supplementary Note S11.

Accordingly, four representative 4-node subnetworks $T_1$–$T_4$ are extracted from the measured testbed and treated as candidate topology states, as shown in Fig. 5(b). The spectral comparison targets their largest Laplacian eigenvalues. For each topology, we construct the nonnegative form $|L|$ of its Laplacian and program it onto the 4 × 4 photonic core (Supplementary Note S11). The largest eigenvalue is related to the maximum weighted node degree, so we use it as an illustrative spectral cost score, with smaller values preferred under the prescribed delay–bandwidth weighting. Figure 5(c) compares the measured maximum eigenvalues with the reference values. The measured accuracies for $T_1$–$T_4$ are >99.20%. $T_3$ has the smallest measured maximum eigenvalue under the criterion. To investigate scalability beyond the experimentally demonstrated core, we next simulate the computation of recurrent eigenvalues for larger subnetwork topologies. A representative 8-node subnetwork is selected. The corresponding signed Laplacian matrix is transformed into a 16×16 nonnegative matrix for intensity-encoded optical computation (Supplementary Note S12). The simulated dominant-eigenvalue accuracy reaches 97.94%.

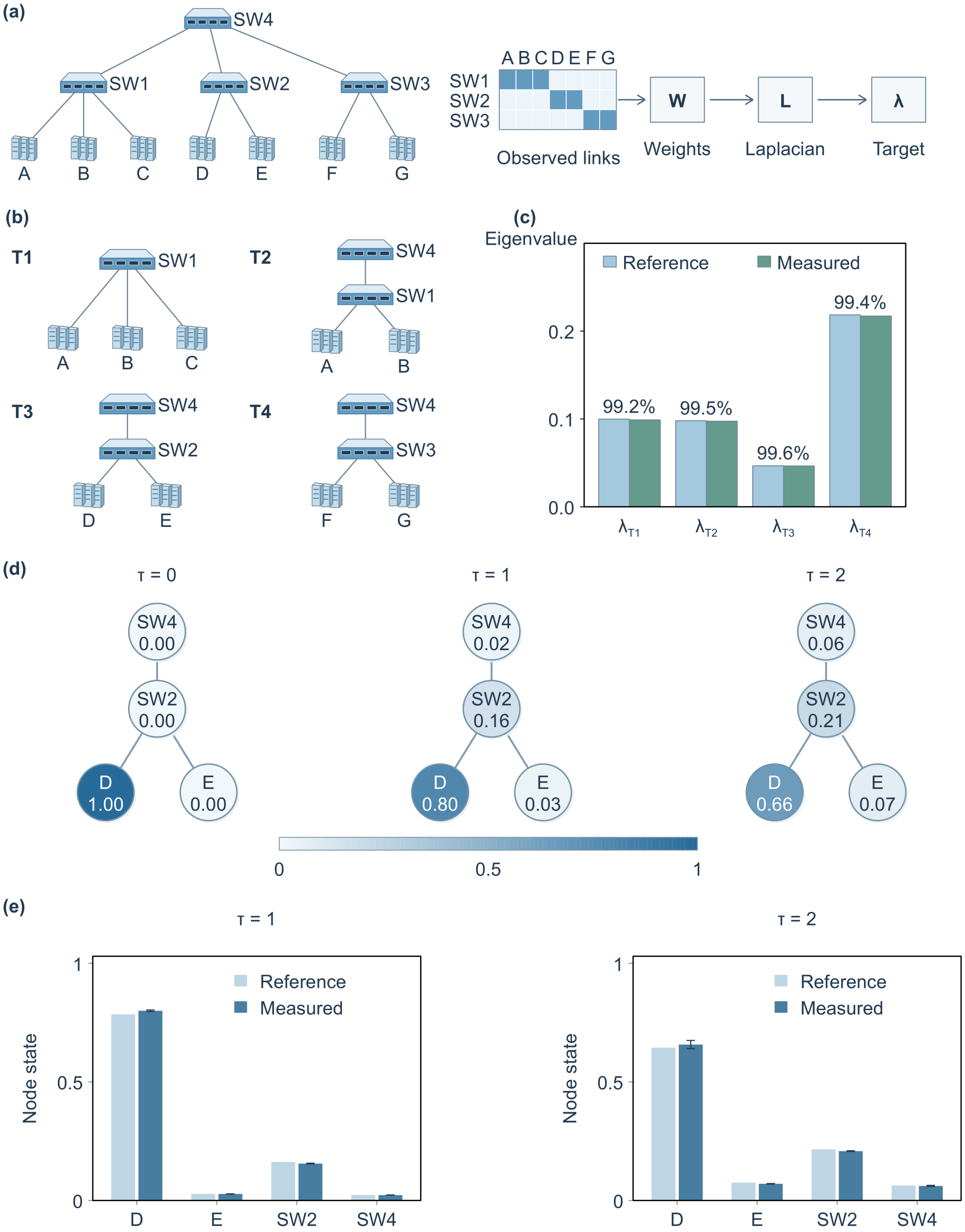

**Fig. 5. Network spectral analysis followed by matrix-exponential diffusion.** **(a)** The experimental datacenter subnetwork with seven servers and four switches, and its mapping from measured links to a weight matrix and Laplacian. **(b)** Four extracted subnetworks, $T_1$–$T_4$. **(c)** Reference and measured largest Laplacian eigenvalues, obtained by programming the nonnegative matrices $|L|$. $T_3$ has the smallest maximum eigenvalue under the prescribed delay–bandwidth cost weighting. **(d)** Diffusion on $T_3$ from a unit signal at node D: the known initial state at $\tau = 0$ and measured mean states at $\tau = 1$ and 2. Node colors and labels indicate signal amplitudes; $\tau$ is dimensionless model time. **(e)** Matrix-exponential references and measured outputs in node order (D, E, SW2, SW4). Bars show means and error bars show ±1 sample standard deviation across three independently initialized complete runs per model time. Relative errors of the mean vectors are 2.03% and 2.34%.

$T_3$ is selected for the matrix-function demonstration. For this subnetwork, with node order (D, E, SW2, SW4), we calculate graph-signal diffusion through a matrix exponential. The signal at dimensionless model time $\tau$ is $x(\tau) = exp(-\tau L)v = e^{-\tau}exp(\tau P)v$. This form uses a fixed matrix $P$ and changes the coefficient sequence to select the model time. We approximate the exponential with a degree-6 polynomial whose coefficients are $a_k = e^{-\tau}\frac{\tau^k}{k!},\ k = 0, \ldots, 6$. The cases $\tau = 1$ and $\tau = 2$ therefore use the same matrix and number of matrix actions. The parameter $\tau$ sets the diffusion in the network model and is independent of the hardware pass interval. The programmed matrix and detailed procedure are provided in Supplementary Note S13. Figure 5(d) uses the known initial state at $\tau = 0$ and measured mean states at $\tau = 1$ and 2. In node order (D, E, SW2, SW4), the means are (0.80, 0.03, 0.16, 0.02) and (0.66, 0.07, 0.21, 0.06), respectively. Figure 5(e) compares the exact matrix-exponential references with these means; error bars show sample standard deviations across three independently initialized complete runs per model time. The relative errors of the mean vectors are 2.03% and 2.34%.

## 7 Discussion

These experiments show how distinct nonlinear matrix computations can share the same recurrent photonic core. With no continued input, the evolving state selects spectral modes and yields eigenvalue and eigenvector estimates; with coefficient-weighted inputs, the same recurrence accumulates matrix powers into polynomial and function actions. Input programming thus links spectral extraction and matrix-function evaluation within one computational framework. Power iteration and Horner recursion provide the algorithmic basis, while the photonic circuit implements their repeated matrix operations with state reuse and optical feedback. The measured eigensolutions and polynomial, exponential and cosine outputs demonstrate how programmable linear photonics can extend from applying a MVM to extracting its spectrum and evaluating its functions.

A potential network application is to use the eigensolver as a control-plane module connected electronically to a separate optical circuit switch (OCS). The switch can retain its routing state while the processor evaluates graph matrices, and the computational dimension and switching port count can be selected independently. Spectral information then forms one input to a controller alongside traffic demand and routing constraints [30–33]. This deployment is a proposed application of the solver. A measured control loop would additionally require explicit graph-to-port mapping, command transfer and assessment of traffic during routing transitions.

Supplementary Note S14 compares the latency of dominant-eigenvalue computation on CPUs, OEO processors and photonic recurrent processors. For the present experimental parameters, 5.6 average iterations at 225 ns round-trip interval correspond to an estimated recurrence time of 1.26 μs. The CPU model accounts for SIMD and multicore parallelism through a size-dependent effective processing rate. All-optical recurrence avoids repeated conversion and electronic feedback between matrix operations, while a shorter integrated loop could further reduce iteration latency. For a $4 \times 4$ matrix, a projected integrated round trip of 0.08 ns gives 0.448 ns over 5.6 iterations, versus 22.4 ns under a CPU effective arithmetic-rate assumption of 10 GFLOP/s. This predicts a 50-fold speedup for the iteration stage alone, rather than a measured end-to-end advantage. The resulting advantage depends on matrix size, feedback delay and interface overhead. Complete solution times must also include matrix programming and settling, initialization, readout and electronic eigenvalue extraction. The present data therefore establish the computational mechanism without establishing an end-to-end speedup over an optimized CPU.

Shortening the optical feedback path could reduce the recurrence interval, provided its loss, gain and bandwidth remain compatible with accurate state recovery. Integrated optical loops have been demonstrated in our earlier processor, but the present SiN experiment uses external EDFAs, filters and delay lines. A compact realization needs a component-level design for gain where required, filtering, feedback control and channel alignment. Reducing pulse duration at fixed optical power also reduces photon number and increases the required readout bandwidth. Consequently, a faster recurrence must be evaluated together with its signal-to-noise ratio and usable iteration count. Throughput and energy per solution must include the recurrence count, matrix updates and continuously powered lasers, amplifiers, heaters and electronic control. This resource accounting separates achievable system performance from optical-core propagation speed.

We have demonstrated nonlinear matrix computation through linear photonic recurrence. Input-state and coefficient programming organize eigenvalue extraction and matrix polynomial and function evaluation within a common recurrence. Experiments on a programmable SiN circuit recover eigensolutions for nonnegative and signed matrices and evaluate polynomial, exponential and cosine actions, while network spectra provide an application of the computed eigenvalues. The results show that repeated linear optical operations can realize nonlinear computations of the programmed matrix. Further development can build on this framework to improve recurrence depth, signed-state recovery and function-evaluation accuracy.

## 8 Methods

**Chip design and fabrication.** The photonic chip, with a reported footprint of $2.8 \times 6.6$ $mm^2$, was fabricated on a SiN platform provided by the CORNERSTONE multi-project wafer service using deep-ultraviolet lithography with a feature size of 250 nm. The platform comprises a 3 μm buried oxide layer, a 2 μm silicon dioxide top cladding and a 300 nm low-pressure chemical-vapor-deposited SiN layer. Strip waveguides, $1 \times 2$ multimode-interference couplers, 90° bends and heaters use standard platform building blocks. The inverse-taper edge coupler has a mode diameter of approximately 3.5 μm and a coupling loss of approximately 5.5 dB per facet.

**Optical recurrent experiment.** An optical pulse sequence was generated by modulating a continuous-wave (CW) laser (Thorlabs TLX1 tunable laser) to form the initial input vector. The light source was set at 10 dBm output power and 1550 nm wavelength. Manual polarization controllers (Thorlabs FPC030) were used to align optical polarization to the chip. The intensity modulator (Thorlabs LNA6213) was modulated by a Tektronix AFG3102C arbitrary function generator (AWG). A 75 ns pulse was used in the computations. Each MZI encoded a matrix element of the target matrix, and the weighted optical signals were combined through waveguide couplers to perform MVM. The processed optical outputs were amplified to compensate for loop losses through erbium-doped fiber amplifiers (EDFAs, Connect Laser), synchronized by optical delay lines (ODLs), and reinjected into the chip for continued recurrent computation. After convergence or set epochs, the optical state was routed to photodetectors for electrical readout and recorded through a 4-channel Keysight DSO-S404A oscilloscope. The recorded vector was used for eigenvalue extraction and matrix function evaluation.

**Electrical programming and readout.** The documented programming hardware includes an Arduino Mega 2560 microcontroller; the supplied calculation batches are accompanied by Python control snapshots and run manifests. The microcontroller configured an AD5370 digital-to-analog converter through the serial peripheral interface according to the fitted MZI transmission responses. A custom 40-channel driver amplified the converter outputs and applied the voltages to the thermo-optic phase shifters. Oscilloscope records were transferred to the computer through the virtual instrument software architecture interface.

**Network measurements.** The experimental testbed consisted of seven commercial servers and four switches deployed in a production data center. Servers A-C were based on the NF5280M5 platform, whereas servers D-G employed the NF5688M6 platform. Four CN2610EL-48T4X2Q switches (SW1-SW4) provided network connectivity among computing nodes. All devices operated under normal service conditions without hardware modification, enabling the collection of realistic network characteristics. Network characterization was performed during off-peak periods to minimize the impact of external traffic. Link latency was measured using ICMP ping with 100 packets of 1024 bytes transmitted per node pair. The average round-trip time (RTT) was recorded, and the one-way latency was approximated as RTT/2. Link bandwidth was measured using iperf3 in Transmission Control Protocol (TCP) mode over a 30-s interval, and the maximum sustained throughput was used as the effective link bandwidth. Latency and bandwidth measurements were collected for all server-to-server, server-to-switch, and switch-to-switch links.

**Acknowledgments:**

**Funding:** This work was supported by the European Union’s Horizon Europe research and innovation programme under grant agreements 101070560 (PUNCH); the UK Engineering and Physical Sciences Research Council (EPSRC) under grant EP/T028475/1 (QUDOS); and by GlitterinTech Limited (Xuzhou, China).

**Author contributions:** YS, HL and QC jointly conceived the idea. YS and LL designed the chip. KW and YW designed the control algorithm with help from CY, CL and YZ. YS, KW and LL performed experiments with help from HL and YW. All authors contributed to the discussion of experimental results. YS, KW and QC wrote the manuscript with help from HL, LL, YW, JD, YY, IW and TL. XZ, RP, and QC supervised and coordinated all the work.

**Competing interests:** GlitterinTech Limited declares a pending patent filed with the China National Intellectual Property Administration (application number: 202610845077.1), which relates to the photonic processor architecture described in this work. IEIT declares a granted patent filed with the China National Intellectual Property Administration (patent number: ZL202511064486.X; publication number: CN120560441B), which relates to the power iteration method. The authors declare no other competing interests.

**Data, code, and materials availability:** All data needed to evaluate the conclusions in the paper are present in the paper and/or the Supplementary Materials. The data that support the findings of this study are available from the corresponding authors on request.